\documentclass[twocolumns,reprint,superscriptaddress,preprintnumbers,amsmath,amssymb,prb,nofootinbib]{revtex4-2}

\usepackage{tikz}
\usepackage{import}
\usepackage{graphicx}
\usepackage{amsmath}
\usepackage{amssymb}
\usepackage{amsthm}
\usepackage{mathtools}
\usepackage{physics}
\usepackage{soul}
\usepackage{subfig}
\usepackage{booktabs}
\usepackage{tabularx}
\usepackage{subfig}
\usepackage{multirow}
\usepackage{tikz}
\usepackage[font=small,labelfont=bf]{caption}
\usepackage[ruled, vlined, linesnumbered, commentsnumbered]{algorithm2e}

\usetikzlibrary{quantikz}

\tikzset{hgate/.append style={fill=lightgray!50}}

\theoremstyle{remark}

\usepackage[colorlinks=true,linkcolor=blue,citecolor=blue,urlcolor=blue]{hyperref}

\newcommand{\myappendixref}[1]{\hyperref[#1]{Appendix~\ref*{#1}}}

\newcommand{\braopket}[3]{\bra{#1} #2 \ket{#3}}

\DeclareMathOperator{\bigoh}{\mathcal{O}}    

\newcommand{\idenmnodim}{\ensuremath{\mathbb{I}}}       

\newcommand{\htimedab}{\ensuremath{h}}   

\newcommand{\siteind}{{\boldsymbol{n}}}

\begin{document}

\title{A noise-robust implementation of time-reversal 
Krylov quantum diagonalization}

\preprint{CERN-TH-2026-329}

\author{Jes\'us Cobos}
\thanks{Corresponding author}
\email{jesus.cobos@ehu.eus}
\affiliation{EHU Quantum Center and Department of Physical Chemistry, University of the Basque Country UPV/EHU, P.O. Box 644, 48080 Bilbao, Spain}

\author{Adam Byrne}
\affiliation{IBM Research}
\affiliation{School of Mathematics, Trinity College Dublin, Ireland} 

\author{Joana Fraxanet}
\affiliation{IBM Research}

\author{Nicola Mariella}
\affiliation{IBM Research}

\author{Enrique Rico}
\affiliation{EHU Quantum Center and Department of Physical Chemistry, University of the Basque Country UPV/EHU, P.O. Box 644, 48080 Bilbao, Spain}
\affiliation{DIPC - Donostia International Physics Center, Paseo Manuel de Lardizabal 4, 20018 San Sebastián, Spain}
\affiliation{IKERBASQUE, Basque Foundation for Science, Plaza Euskadi 5, 48009 Bilbao, Spain}
\affiliation{European Organization for Nuclear Research (CERN),  Theoretical Physics Department, CH-1211 Geneva, Switzerland}

\author{Sergiy Zhuk}
\affiliation{IBM Research}
 
\begin{abstract}

Krylov quantum diagonalization methods have emerged as a promising use case for quantum computers. However, many existing implementations pose challenges on near-term quantum hardware due to their instability in noisy settings and the need for controlled operations. We implement the recently developed Krylov Time Reversal (KTR) \cite{mariella2025quantumkrylovsubspacediagonalization} algorithm on \texttt{ibm\_basquecountry} and develop efficient, data-driven thresholding and denoising techniques that considerably improve the method's quality and stability in realistic settings. Moreover, these approaches extend to any KQD algorithm for ground state energy estimation. The resulting algorithm achieves a relative ground-state energy precision of $6.5 \cdot 10^{-3}$ and $9.3\cdot10^{-2}$ with respect to DMRG for a spin lattice gauge theory with 35 and 55 qubits, respectively.

\end{abstract}

\maketitle

\section{Introduction}

Krylov quantum diagonalization (KQD) provides a powerful non-variational framework for estimating ground- and excited-state energies of many-body systems on quantum computers by projecting a system's Hamiltonian into a Krylov subspace generated by real-time evolution~\cite{yoshioka2025krylov}. 

Of critical importance to KQD is the ability to efficiently and accurately estimate the Krylov matrices. In general, these matrix elements are complex-valued, and so require the Hadamard test and controlled time evolutions for their estimation, which introduces a large overhead in near-term architectures. To mitigate these computational challenges, existing approaches have explored symmetry constraints~\cite{PhysRevA.105.022417,yoshioka2025krylov,byrne2025quantumsuperkrylovmethod}, relocating the controlled operations in initial state preparation \cite{yoshioka2025krylov}, and alternative measurement strategies \cite{mohammadipour2026efficientshotallocationspectral}, such as sampling-based techniques~\cite{yu2025quantumcentricalgorithmsamplebasedkrylov}, or the use of time-reversal symmetry operators~\cite{mariella2025quantumkrylovsubspacediagonalization} to reduce the cost of estimating the Krylov matrix on quantum devices. In this work, we implement the Krylov Time Reversal (KTR) protocol on an IBM quantum processor, which reformulates Krylov matrix estimation as measuring standard Hermitian observables, and improve its tolerance to errors in the Krylov matrix entries.

KQD methods are notoriously sensitive to errors in the Krylov matrix entries due to an intrinsic ill-conditioning. This may lead to outputs that violate expected properties, such as the minimality of the true ground-state energy, hindering result verification. Eigenvalue thresholding \cite{epperly_2022, Shen_2023} has been proposed to address this issue, but requires estimating the error magnitude. Errors originate from algorithmic approximations \cite{PhysRevX.11.011020}, finite sampling \cite{Lee_2024} and environmental noise in quantum hardware. Well-known bounds control the first two sources of error. However, the latter is hard to quantify because of its complexity and variability. A complete modeling of the noise quantum channel is infeasible in practice due to the complexity of quantum state tomography \cite{PhysRevLett.108.070502}, without the introduction of extra assumptions on the sparsity of the noise in the Pauli transfer basis \cite{van_den_Berg_2023}. To improve the stability of KQD methods in realistic quantum hardware settings with minimal overhead, we develop a threshold estimation technique based on sample bootstrapping \cite{Efron1993}, which uses only hardware data and introduces minimal statistical assumptions about the noise channel. This thresholding procedure ensures that the resulting Krylov energy upper-bounds the true ground-state energy. To further improve the energy estimate, we introduce an efficient Bayesian denoising technique tailored to KQD methods, which drastically reduces errors in Krylov matrix entries.

KTR removes the need for controlled time evolution and ancillary-assisted measurements. Moreover, it halves the maximum evolution time required to estimate each matrix element. This structural advantage significantly reduces overall circuit depth and enhances compatibility with shallow near-term architectures, while also reducing the total evolution time required in long-term fault-tolerant operations, where the algorithmic complexity is dominated by the implementation of $T$ gates needed to realize arbitrary angle rotations \cite{PhysRevA.71.022316, gidney2024magicstatecultivationgrowing, bothe2026efficientcliffordtsynthesissmallangle}. Additionally, standard quantum Krylov approaches require far fewer classical computational resources for diagonalization than sample-based methods, whose efficiency depends on the sparsity of the system's ground state in the computational basis. We put these principles into practice and demonstrate the viability of KTR in a realistic setting. We implement KTR for the $\mathbb{Z}_2$-Higgs LGT on a chain of 35 and 55 qubits, achieving a relative error with respect to DMRG of $6.5\cdot10^{-3}$ and $9.3\cdot10^{-2}$, respectively.

This paper is organized as follows: In Sec.~\ref{sec:ktr}, we review the KTR algorithm and the rigorous conditions under which it can be applied. We describe its implementation on \texttt{ibm\_basquecountry} in Sec.~\ref{sec:demonstration-higgs-z2}. We briefly present the model in Sec.~\ref{subsec:z2hm}, and its time-reversal symmetry in Sec.~\ref{subsec:time_reversal}. In Sec.~\ref{subsec:pencil_measurement}, we outline the measurement process for the model's non-diagonal KTR observables. We report the results in Sec.~\ref{subsec:result-q-hardware}. In Sec.~\ref{sec:KQD_stabilization}, we introduce the novel thresholding and denoising procedures.

\begin{figure*}
    \includegraphics[width=0.9\textwidth]{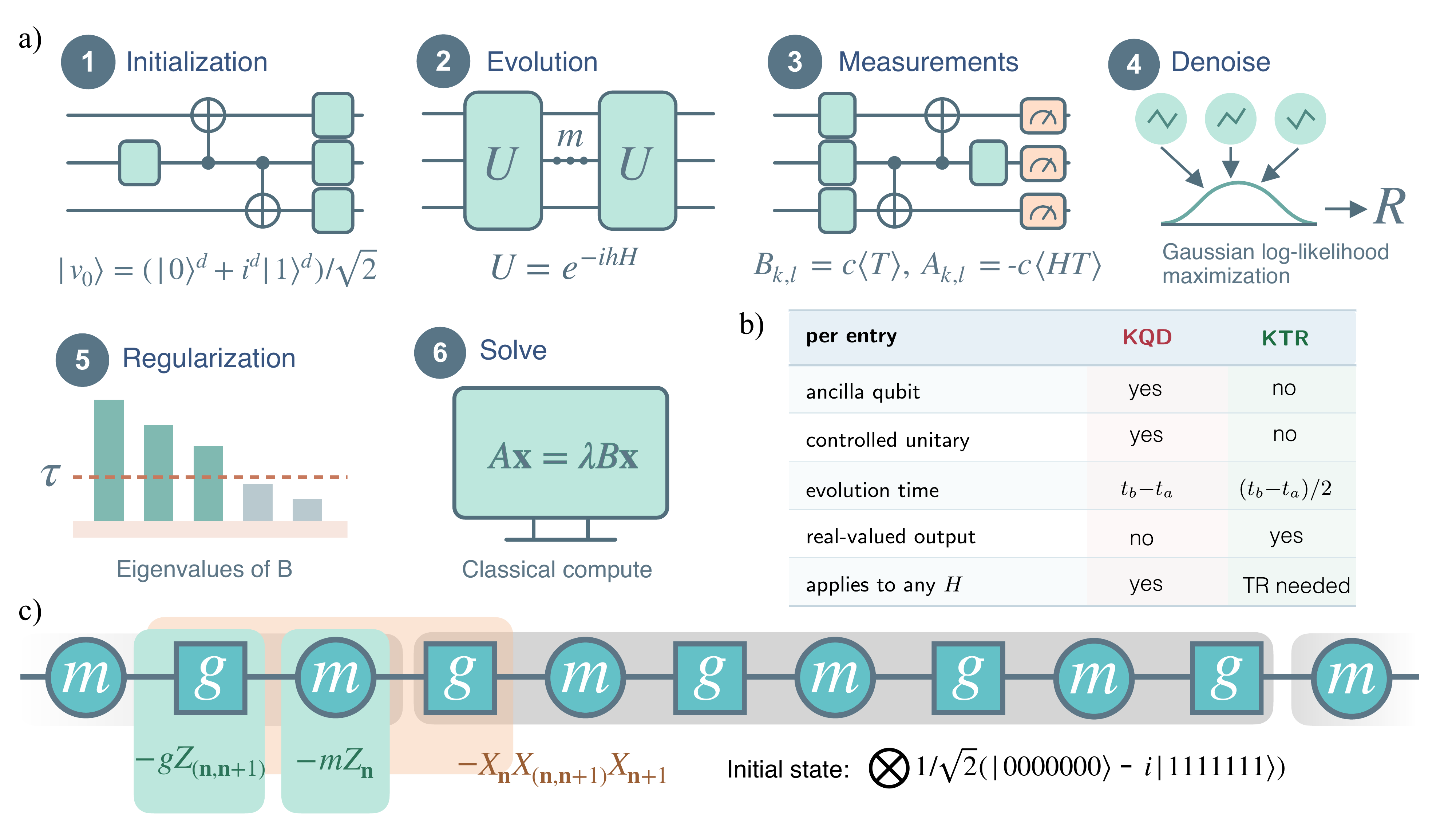}
    \caption{Summary of the KTR implementation for ground state energy estimation on IBM's quantum hardware, for the $\mathbb{Z}_2$-Higgs model. (a) Schematic representation of the KTR workflow. (a1)--(a2) Multiple time evolutions with distinct times $h = \Delta t (k - l)$ are applied over an initial state $\ket{v_0}$ that stabilizes the time-reversal operator $T$. (a3) A family of observables is measured at each time step to populate a noisy matrix pencil $\tilde{M} = (\tilde{A}, \tilde{B})$. (a4) A convex optimization program that combines multiple noisy pencils is solved to reduce the error in the entries of the pencil $\tilde{M}$. Such program is formulated using a Bayesian reasoning that accounts for the algebraic structure of $\tilde{M}$ and introduces minimal assumptions on the statistics of the noise. (a5) Bootstrap data is used to estimate a threshold value to regularize the generalized eigenvalue problem (a6) from which the ground state energy is estimated. (b) Comparison between KQD and KTR. The latter eliminates the need for ancilla qubits and controlled operations to populate $\tilde{M}$ under the existence of a time-reversal operator. Additionally, KTR halves the evolution time at each Krylov time-step. (c) Schematic representation of the $\mathbb{Z}_2$-Higgs model on a chain. Spin $1/2$ matter (circles) and gauge (square) degrees of freedom live on the nodes and edges of the graph respectively. Mass and electric energies are single-body terms, while the interaction is three-body. We depict a block GHZ initial state with size $d=7$.}
    \label{fig:protocol}
\end{figure*}

\section{Krylov Quantum Diagonalizaton with time-reversal symmetries}
\label{sec:ktr}

Given a Hamiltonian $H$ and a fixed reference, KQD~\cite{parrish2019,stair-multiref-quantum-kry,PRXQuantum.2.040352,PRXQuantum.3.020323,PhysRevA.105.022417,PRXQuantum.2.010333,Shen_2023} approximates the low-lying spectrum of $H$ by a Rayleigh--Ritz projection onto the Krylov subspace generated by unitary evolutions. 
\begin{equation}
    \ket{v_m} \coloneqq e^{-\imath m \Delta t H}\ket{v_0}.
\end{equation}
In particular, if $\eta = \left|\bra{\lambda_0}\ket{v_0}\right| >0$, it approximates the lowest eigenvalue of $H$, up to precision $\epsilon = \widetilde{\lambda}_0 - \lambda_0$, with $m = 1, 2, \dots K$. For some $K \sim \mathcal{O}(\left\| H \right\| \Delta^{-1} \log(\eta^{-1}\epsilon^{-1}))$ and $\Delta t \leq \pi/ 2\left\| H \right\|$ \cite{epperly_2022}, where $\Delta = \lambda_1 - \lambda_0$ is the \textit{gap} of $H$ and $\left\| H \right\|$ denotes the spectral norm.
The spectrum is obtained by solving a $m\times m$ generalized eigenvalue problem (GEP) $A\mathbf{x} = \lambda B \mathbf{x}$, with
\begin{subequations}
\begin{align}
    \label{eq:kqd-mat-entries_A}
    A_{k, l} =& \braopket{v_k}{H}{v_l},\\
    \label{eq:kqd-mat-entries_B}
    B_{k, l} =& \bra{v_k}\ket{v_l},
\end{align}
\end{subequations}
whose lowest Ritz value $\widetilde{\lambda}_0$ approximates the ground energy of $H$~\cite{epperly_2022,Kirby2024analysisofquantum}. We call pencil $M = (A, B)$ to the pair of matrices defining the GEP. Both $A$ and $B$ are Hermitian--Toeplitz, since they depend only on the time difference $\Delta t(l-k)$, so only $\bigoh(m)$ entries are needed for their construction. The matrix $B$ is introduced due to the non-orthogonality of the Krylov basis vectors $\ket{v_m}$. We note that this is a consequence of fundamental quantum speed limits (Appendix \ref{app:speed-limit-non-orthogonality}) for the uniform time step $\Delta t$.

In general, the entries of $M$ are complex, and their estimation requires a \emph{Hadamard test}, relying on \emph{controlled} application of $e^{-\imath (t_b - t_a) H}$ --
a costly operation for near-term devices, both in terms of gate fidelity and circuit depth. KTR~\cite{mariella2025quantumkrylovsubspacediagonalization} removes the need for controlled evolution whenever $H$ admits a \emph{time-reversal operator}: a Hermitian involution $T$ ($T=T^\dagger$, $T^2=\idenmnodim$) that anticommutes with the Hamiltonian. The unitarity of $T$ then implies $T e^{-\imath t H} T = e^{\imath t H}$,
i.e. conjugation by $T$ reverses the direction of time evolution.
The reference state is chosen\footnote{
    For more general settings see~\cite[Appendix C]{mariella2025quantumkrylovsubspacediagonalization}.
} to stabilize $T$ up to sign,
\begin{equation}
    T\ket{v_0} = c\ket{v_0},
    \label{eq:sabilizerness}
\end{equation}
with $c\in \{\pm 1\}$.
Such Hamiltonians and reference states are not exotic: for $H$ written as a sum of Pauli strings,
condition $\{H, T\}=0$ is an XORSAT instance over $\mathbb{F}_2$ in the Pauli parameterization of $T$,
solvable (or certified infeasible) by Gaussian elimination in time polynomial in the number of qubits,
and $\ket{v_0}$ can be prepared as the image of an arbitrary state under the projector $P=(T+\idenmnodim)/2$ (or its complement). 

Under these two conditions, the following identities hold ~\cite{mariella2025quantumkrylovsubspacediagonalization}.
\begin{subequations}
    \begin{align}
        A_{k,l} &= - c\, \braopket{v_h}{H T}{v_h} \in \imath\mathbb{R}, \label{eq:A_T} \\
        B_{k,l} &= c\,\braopket{v_h}{T}{v_h} \in \mathbb{R} \label{eq:B_T}
    \end{align}
\end{subequations}
for $h = (l-k)/2$. Two features of \eqref{eq:A_T}--\eqref{eq:B_T} drive the hardware advantage. First, both $B_{k, l}$ and $A_{k, l}$ are recast as expectation values of the \emph{Hermitian} observables $T$ and $\imath H T$ on the single state $\ket{v_h}$, so they can be measured directly without any controlled-unitary or ancillary qubit. Second, the state that must be prepared evolves only up to $\Delta t(l-k)/2$ rather than the full displacement $\Delta t(l-k)$, halving the required circuit depth (equivalently the Trotter step count) for every matrix entry. Combined with the Toeplitz structure, a full $m\times m$ pencil is obtained from $\bigoh(m)$ half-depth control-free circuits. This constitutes the KTR estimator (see~\autoref{alg:time-reversal-krylov} and Fig.~\ref{fig:protocol}(a)-(c)):
compute a time-reversal operator $T$ for $H$,
prepare a compatible $\ket{v_0}$,
and populate $M$ from the two families of real/imaginary expectation values in \eqref{eq:A_T}--\eqref{eq:B_T} before solving the resulting classical GEP. For $k$-local Pauli Hamiltonians, the time-reversal operator $T$ is necessarily a $(N-k)$-local operator to satisfy $\left\{H, T\right\} = 0$, since $T$ must anti-commute with each term of $H$ individually. In Sec. \ref{subsec:pencil_measurement}, we outline the process of measuring non-local, non-diagonal observables on quantum hardware in the context of KTR.

In realistic settings, there is only access to a noisy pencil $\widetilde{M} = (\widetilde{A},\widetilde{B})$, due to algorithmic, sampling, and/or hardware errors. In this case, the GEP must be regularized by \textit{spectral thresholding}~\cite{epperly_2022, Shen_2023} before diagonalization. This arises from the inherent ill-conditioning of $B$ due to the non-orthogonality of Krylov basis vectors (Appendix \ref{app:speed-limit-non-orthogonality}). Quantifying the error in $\widetilde{M}$ is critical to ensure both the quality and consistency of QKD. We call $\widetilde{\lambda}_0$ \textit{consistent} when $\widetilde{\lambda}_0 \geq \lambda_0$. We use the term \textit{quality} to refer to a small error $| \widetilde{\lambda}_0 - \lambda_0 |$. A spectral threshold $\tau$ below the noise often leads to inconsistent outputs. A threshold value far from the noise floor reduces result quality.  Theoretical bounds control sampling and algorithmic errors. However, these are not usually available for hardware errors. Previous quantum experiments \cite{yoshioka2025krylov} have resorted to heuristics based on the expected scaling of $\widetilde{\lambda}_0 - \lambda_0$ with increasing Krylov dimension $\mathcal{O}(e^{-K})$ \cite{epperly_2022} to determine the value of the threshold. However, optimization parameters, such as the threshold search space, can dramatically affect the results. In Sec.~\ref{subsec:threshold}, we devise a hardware-based approach to estimate the threshold value using bootstrapping~\cite{fishman1995montecarlo} and empirically demonstrate its consistency across multiple KTR executions. In Sec.~\ref{subsec:denoising} we introduce a Bayesian denoising algorithm which can be applied to any flavor of KQD to improve the quality of the experiments. We formulate a convex constrained optimization problem that we can solve in $\mathcal{O}(\mathrm{poly}\,m)$ time, yielding a denoised pencil $\widetilde{M}^{\mathrm{D}}$. We benchmark the denoised GEP output against DMRG and observe consistent results with $10^{-3}$ precision.

\begin{algorithm}[h]
    \caption{{KTR}}
    \label{alg:time-reversal-krylov}
    \KwData{{Hamiltonian $H$ with time-reversal symmetry, time displacements $\mathcal{T}$, spectral threshold $\epsilon>0$.}}
    \KwResult{{Estimate of the eigenpairs $(\lambda,\mathbf{x})$ of $(A,B)$.}}
    \BlankLine
    \BlankLine
    {
    Compute a time-reversal operator $T$ of $H$;\\
    Prepare the compatible initial state $\ket{v_0}$;\\ 
    $c\leftarrow \bra{v_0}T\ket{v_0}$;\\
    \BlankLine
    -----Construct overlap matrices-----\\
    \For{$t_b \in \mathcal{T}$}{
    $h \leftarrow (t_b-t_0)/2$;\\
    $B_{0,b} \leftarrow c\bra{v(\htimedab)}T\ket{v(\htimedab)}$;\\
    $A_{0,b} \leftarrow
    \imath c \bra{v(\htimedab)} (\imath HT) \ket{v(\htimedab)}$;\\
    ---Exploit Hermitian-Toeplitz structure---\\
    \For{$a=0,1,...,b$}{
    $B_{k, l} \leftarrow B_{0,b-a}$,\,\, $B_{b,a} \leftarrow \overline{B}_{k, l}$;\\
    $A_{k, l} \leftarrow A_{0,b-a}$,\,\, $A_{b,a} \leftarrow \overline{A}_{k, l}$;\\
    }
    }
    \BlankLine
    -----Perform spectral thresholding-----\\
    $(V,\Sigma)\leftarrow \mathsf{Eigen}(B)$;\\
    Retain columns of $V$ with $\Sigma_{ii}\ge\epsilon$ to form $V_\epsilon$;\\
    $A_\epsilon\leftarrow V_\epsilon^\dagger A V_\epsilon$;\\
    $B_\epsilon\leftarrow V_\epsilon^\dagger B V_\epsilon$;\\
    $\{(\lambda, \mathbf{x})\} \leftarrow \mathsf{Eigen}(A_\epsilon, B_\epsilon)$;}
\end{algorithm}

\section{KTR demonstration in the $\mathbb{Z}_2$-Higgs gauge model}
\label{sec:demonstration-higgs-z2}

\subsection{The $\mathbb{Z}_2$-Higgs model} \label{subsec:z2hm} 

We demonstrate KTR on quantum hardware for the computation of the ground state energy of the $\mathbb{Z}_2$-Higgs gauge model \cite{fradkin2013field, cobos2025} on an open chain containing spin-$1/2$-matter field on the L nodes and spin-gauge field in the $L-1$ links as in Fig.~\ref{fig:protocol}(d). We note that $N=2L-1$ is the total number of qubits. The Hamiltonian of this model is
\begin{equation}
    \begin{split}
    H ={}& -h\sum_{{\siteind=1}}^{L}Z_\siteind - g\sum_{\siteind=1}^{L-1}Z_{(\siteind,\siteind+1)}\\
    &-\sum_{\siteind=1}^{L-1}X_\siteind\,X_{(\siteind,\siteind+1)}\,X_{\siteind+1}\;\equiv\;H_1+H_3,
    \end{split}
    \label{eq:z2hm_ham}
\end{equation}
where $H_1$ collects the terms of one-body (mass and electric) and $H_3$ the terms of three bodies (hopping). The labels $\boldsymbol{n}$ and $(\boldsymbol{n}, \boldsymbol{n}+1)$ refer to nodes and edges of the chain, respectively.
We denote the eigenstates of the Pauli matrices as $Z \ket{0} = \ket{0}$, $Z \ket{1} = -\ket{1}$ and $X\ket{+} = \ket{+}$, $X\ket{-} = -\ket{-}$. 

As in every gauge model, in addition to Hamiltonian \eqref{eq:z2hm_ham}, one introduces the additional constraint
\begin{equation}
    G_\siteind \ket{\psi} = \pm \ket{\psi}
\end{equation}
which states the absence $(+)$ or presence $(-)$ of static background charges. For the $\mathbb{Z}_2$-Higgs gauge model, the gauge transformation generator is the following
\begin{equation}
    G_\siteind = Z_{(\siteind-1, \siteind)} \, Z_{\siteind} \, Z_{(\siteind, \siteind+1)}.
\end{equation}
This operator commutes with the model's gauge Hamiltonian, $\left[H, G_\siteind \right] = 0$, so its eigenvalues are conserved.

This model is non-integrable, as it maps to a quantum Ising model with transverse and longitudinal fields through a Kramers-Wannier duality \cite{PhysRev.60.252}. We choose the gauge model over the Ising dual because no time-reversal operator exists for the latter \cite{mariella2025quantumkrylovsubspacediagonalization}. This shows that duality transformations may enable the study of models otherwise incompatible with KTR.

\subsection{Time-reversal operator} \label{subsec:time_reversal}

The choice of time-reversal operator $T$ matters for execution on current quantum processors, as it fixes the complexity of the diagonalization circuits needed to measure the observables that populate $M$. Since $H_1$ contains a single-qubit operator acting on every qubit, any Pauli string anticommuting with all of them must act non-trivially on every qubit; thus $T$ is necessarily global. We take the tensor product of all Pauli $Y$ operators over the chain as the time-reversal operator
\begin{equation}
    T = \bigotimes_{k = 1}^N Y_k,
    \label{eq:T}
\end{equation}
where the roman subscript $k$ for Pauli's labels qubits regardless of its nature, gauge or matter. However, this operator is non-unique. The rest of the solutions are generated by all the products of gauge transformation operators over \eqref{eq:T}, which yields a total of $2^L$ solutions.

For the initial state, we choose
\begin{equation}
    \begin{aligned}
        \ket{v_0} & = \bigotimes_{k=1}^s \left[ \frac{1 + Y^{\otimes d_k}}{\sqrt{2}} \right] \ket{0}^{\otimes d_k} \\
        &= \bigotimes_{k = 1}^s \frac{1}{\sqrt{2}} \left[ \ket{0}^{\otimes d_k} + i^{d_k} \ket{1}^{\otimes d_k} \right],
        \label{eq:t_stabilizer_state}
    \end{aligned}
\end{equation}
which is a tensor product of $s = \lfloor N/d\rfloor$ GHZ states on subchains of length 
\begin{equation}
    d_k = \begin{cases}
        d & \mathrm{if} \; k < s \\
        N - (s-1)d & \mathrm{if} \; k = s
    \end{cases}
\end{equation} 
of the larger chain, as depicted in Fig.~\ref{fig:protocol}(d). This choice reduces overhead in the initial state preparation stage, as implementing $(1\pm T)/\sqrt{2}$ requires depth that grows linearly with system size. Although extremely large GHZ states have been prepared on quantum hardware with enough fidelity to verify genuine long-range entanglement \cite{javadiabhari2025bigcatsentanglement120}, we restrict to $d=7$, since the quality of the initial state is critical to KTR performance. We measure the fidelity of our initial state as a function of the block size in Appendix~\ref{app:block_ghz}. In Fig.~\ref{fig:circuits} we sketch the initial state preparation circuits. The initial state preparation and measurement processes are closely related, as both involve preparing stabilizer states. We outline this relation in Appendix~\ref{app:block_ghz}. The initial state has an overlap $|\bra{0^{2L-1}}\ket{v_0}|^2 = 2^{-s}$ with the ground-state of $H_1$. No initial state is gauge invariant, as the time-reversal operator anti-commutes with the gauge generators. The Krylov subspace therefore spans several gauge sectors. The lowest energy state of $H$ over all sectors is that without static charges $G_{\boldsymbol{n}}\ket{\psi} = \ket{\psi} \; \forall \boldsymbol{n}$. 

We use second-order Trotter decomposition to simulate the dynamics of the $\mathbb{Z}_2$-Higgs model. In Fig.~\ref{fig:circuits}(b) we sketch the circuits implementing the Trotter dynamics. We set one Trotter layer per Krylov dimension to minimize algorithmic errors.

\subsection{Pencil measurement} \label{subsec:pencil_measurement}

To populate the pencil $\widetilde{M}$ for the $\mathbb{Z}_2$-Higgs model, we measure the expectation values of the following commuting sets of observables
\begin{subequations}
    \begin{align}
        & \mathcal{S}_T = \left\{T\right\}, \label{eq:S_T} \\
        & \mathcal{S}_1 = \left\{ Q_k \right\} = \left\{ Z_kT \right\}_{k = 1}^{N}, \label{eq:S_1} \\
        & \mathcal{S}_3 = \left\{ R_{(\boldsymbol{n}, \boldsymbol{n}+1)} \right\} = \left\{ X_{\boldsymbol{n}} X_{(\boldsymbol{n}, \boldsymbol{n}+1)} X_{\boldsymbol{n}+1} T \right\}_{l = 1}^{L-1}. \label{eq:S_3}
    \end{align}
    \label{eq:pencil_observables}
\end{subequations}
These operators are non-diagonal, so a change of basis must be introduced before measurement. Such a change of basis $C$ is, by definition, a Clifford unitary that maps the given observables into a subset of the diagonal Pauli subgroup generated by $\left\{ Z_k \right\}_{k = 1}^N$, for which the quantum processor physically implements measurement. The observables \eqref{eq:pencil_observables} do not commute qubit-wise, so the diagonalization circuits must include entangling gates when measuring multiple observables (\textit{grouping}) with a single circuit. On a chain of qubits with linear connectivity, the entangling depth of the circuit decomposition for an arbitrary Clifford is $\mathcal{O}(N)$ \cite{Bravyi_2021}. This bound is saturated by the Clifford circuits required to simultaneously measure each set \eqref{eq:pencil_observables} because the observables are global. Properly implementing such Clifford circuits is infeasible with current noise levels. This implies that the sets \eqref{eq:pencil_observables} must be further divided to reduce circuit complexity in traditional measurement schemes. We acknowledge that classical shadows \cite{huang2020predicting} enable simultaneous measurement of all observables in \eqref{eq:pencil_observables} with minimal sampling overhead. However, they also require implementing complex Clifford unitaries for the global observables that we consider. 

In the case that a set of commuting observables is not a group, as in \eqref{eq:pencil_observables}, the corresponding diagonalization Clifford is not unique \cite{Crawford_2021}. This freedom allows us to test different diagonalization circuits and find the optimal one in a noisy setting. We must minimize circuit depth and the weight of the diagonal observables to prevent error accumulation. Additionally, fewer circuit repetitions decrease execution time. However, these metrics cannot be minimized simultaneously with global observables \eqref{eq:pencil_observables}. We make use of block-GHZ diagonalization circuits (Fig.~\ref{fig:circuits}) with variable block size $d$ to control these quantities and find the optimal $d$ in our setting. These circuits have an entangling depth of $\lceil d/2 \rceil$. We further develop the design of diagonalization circuits and quantify the block-GHZ fidelity and the pencil error for different $d$ in Appendix~\ref{app:block_ghz}.

We must measure the observable $T$ individually, as it anti-commutes with all observables in $\mathcal{S}_{1}$ and $\mathcal{S}_3$. We use the inverse of the circuit in Fig.~\ref{fig:circuits}(a) as the diagonalization circuit. To measure $\mathcal{S}_1$, we divide this set further into a batch of subsets with $d$ observables, each containing $Q_k$ for $k$ in each block, and measure these subsets individually. We sketch the diagonalization circuits in Fig.~\ref{fig:circuits}(c-d) of Appendix \ref{app:block_ghz}. We apply the same reasoning to $\mathcal{S}_3$. In this case, a GHZ block of size $d$ contains $\lfloor (d-1)/2 \rfloor$ interaction terms when one edge is a matter qubit. We ensure this holds in our circuits. The total number of circuits required to measure all the observables on a chain with $L$ matter sites for fixed $d$ is
\begin{equation}
    N_c = \left \lceil \frac{2L-1}{d} \right \rceil + \left \lceil \frac{2(L-1)}{d-1} \right \rceil + 1.
\end{equation}
This approach suits current quantum processors because it reduces the Pauli weight of the measured observables and lets circuit depth be traded for more circuit executions. The overhead associated with the state preparation and measurement stages is considerably reduced in the fault-tolerant regime, where Clifford operations are cheap to implement \cite{PhysRevLett.97.180501}.

\subsection{Quantum hardware experiments}
\label{subsec:result-q-hardware}

\begin{figure*}
    \centering
    \includegraphics[width=0.99\linewidth]{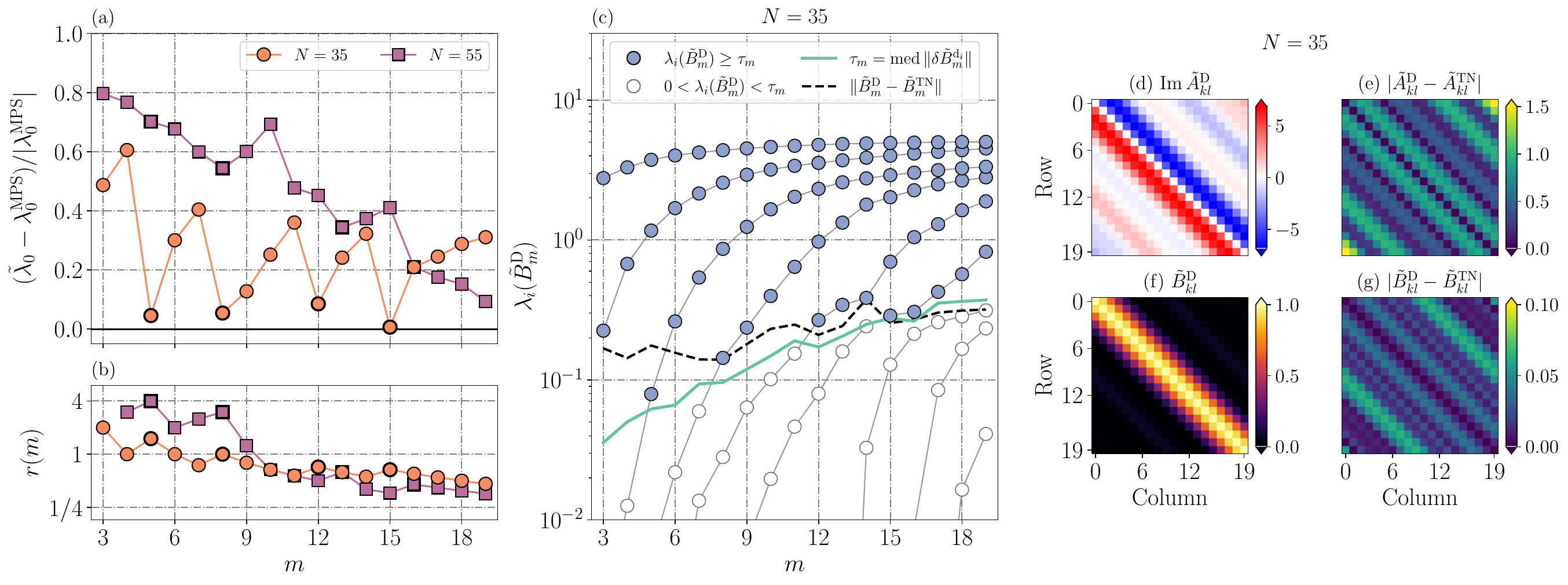}
    \caption{Performance of the KTR algorithm executed on \texttt{ibm\_basquecountry} for the $N = 35$ and $N=55$ chains. The reported data have been post-processed using the Bayesian denoising procedure described in Sec. \ref{subsec:denoising}. (a) Ground state energy as a function of the Krylov dimension $m$ of the $\mathbb{Z}_2$-Higgs model for couplings $h=1$, $g=0.05$, around the critical point. The DMRG energy is $\lambda_0^{\mathrm{MPS}}(N=35) = -23.227$ and $\lambda_0^{\mathrm{MPS}}(N=55) = -36.330$. The relative energy error of the Krylov energy $\tilde{\lambda}_0$ w.r.t. DMRG at its minimum value is $6.5 \cdot 10^{-3}$ for $N=35$ and $9.3\cdot10^{-2}$ for $N=55$. In all cases, the energy estimate is consistent. (b) Resolved ratio $r(m)$ of the denoised $\widetilde{B}^{\mathrm{D}}$ matrix computed using the bootstrap-based approach described in Sec.~\ref{subsec:threshold}. The peaks of $r(m)$, which coincide with dips in the energy, are indicated by black edges on the markers. An increase in the resolved ratio correctly indicates the addition of consistent directions in Krylov space. (c) Positive part of the spectrum of $\widetilde{B}^{\mathrm{D}}$ for $N=35$. We project the Krylov pencil $\widetilde{M}^\mathrm{D}$ onto the subspace of eigenvalues above the noise threshold before solving the GEP. The eigenvalues corresponding to the vectors (not) surviving the projection are colored in blue (white). The green line indicates the bootstrap-based threshold estimate. The black dashed line indicates an MPS-based estimation of the true error norm $\left\| \delta B \right\|$. (d)-(g) Entries and absolute errors of the denoised pencil $\widetilde{M}^{\mathrm{D}}$ matrices for $N=35$.}
    \label{fig:results_main}
\end{figure*}

We execute KTR on \texttt{ibm\_basquecountry}, an IBM Heron r2 processor (details in Appendix \ref{app:hardware}) for the $\mathbb{Z}_2$-Higgs model on $L=18$ ($N = 35$) and $L=28$ ($N =55$) chains. In both cases, we set $h=1$, $g=0.05$, and $\lambda=1$, values close to the model's confinement transition, where long-range entanglement is maximal and sparsity in any Pauli basis is minimal \cite{yu2025quantumcentricalgorithmsamplebasedkrylov}. In this regime, DMRG \cite{itensor} predicts a ground-state energy of $\lambda_{0}(N=35) = -23.227$ and $\lambda_{0}(N=55) = -36.330$. For the Trotter circuits, we set $\Delta t = 0.05$ on the $N=35$ chain and $\Delta t = 0.025$ on the $N=55$ chain. We take $2^{16}$ samples per circuit. Operator Dephasing Renormalization (ODR) calibration doubles the number of circuits (Appendix~\ref{sec:error_mitigation}). We report the results in Fig.~\ref{fig:results_main}.

The hardware pipeline is as follows: We run KTR twice for each system size to obtain a batch of noisy pencils $\{ \widetilde{M}^{(r)}\}_{r=1}^2$. These matrix entries incorporate the error suppression and mitigation techniques outlined in Appendix~\ref{sec:error_mitigation}. We then pass the pencils to the Bayesian denoising algorithm (Sec.~\ref{subsec:denoising}), which returns a denoised pencil $\widetilde{M}^{\mathrm{D}}$. We estimate the bootstrap threshold (Sec.~\ref{subsec:threshold}) for each Krylov dimension before regularizing and solving the GEP. In Fig.~\ref{fig:results_main}(a) we display the resulting Krylov energy $\widetilde{E}(m)$ as a function of the Krylov dimension $m$, and compare it with the DMRG value. We achieve a minimum relative energy error of $6.5 \cdot 10^{-3}$ at $m=15$ in the $N=35$ chain and of $9.3 \cdot 10^{-2}$ at $m = 19$ in the $N=55$ chain. The energy is consistent for every $m$, demonstrating the effectiveness of the bootstrap thresholding procedure. In Fig.~\ref{fig:results_main}(b), we report the ratio of eigenvalues kept to discarded (\textit{resolved ratio}, Sec.~\ref{subsec:threshold}) as a function of $m$. An increase in this quantity for successive Krylov dimensions indicates the addition of a new, consistent dimension in the resolved Krylov subspace. When this occurs, the energy estimation error decreases accordingly. In Fig.~\ref{fig:results_main}(c), we show the spectrum of $\tilde{M}^\mathrm{D}$ for the $N=35$ chain. The bootstrap threshold correctly reflects an expected monotonicity as $m$ increases. This follows because additional Krylov vectors are noisier, as they are realized with longer-depth circuits. In Fig.~\ref{fig:results_main}(d--g), we plot the entries of the denoised pencil $\tilde{M}^{\mathrm{D}}$. In Fig.~\ref{fig:additional_data_large}, we provide the spectrum and matrix entries of $\tilde{M}^{\mathrm{D}}$ for the $N=55$ chain.

\section{KQD stabilization in a noisy setting} \label{sec:KQD_stabilization}

\subsection{Threshold estimation} \label{subsec:threshold}
\label{section:noise-thresholding}

\begin{figure*}
    \centering
    \hspace*{-0.4cm}
    \includegraphics[width=0.99\linewidth]{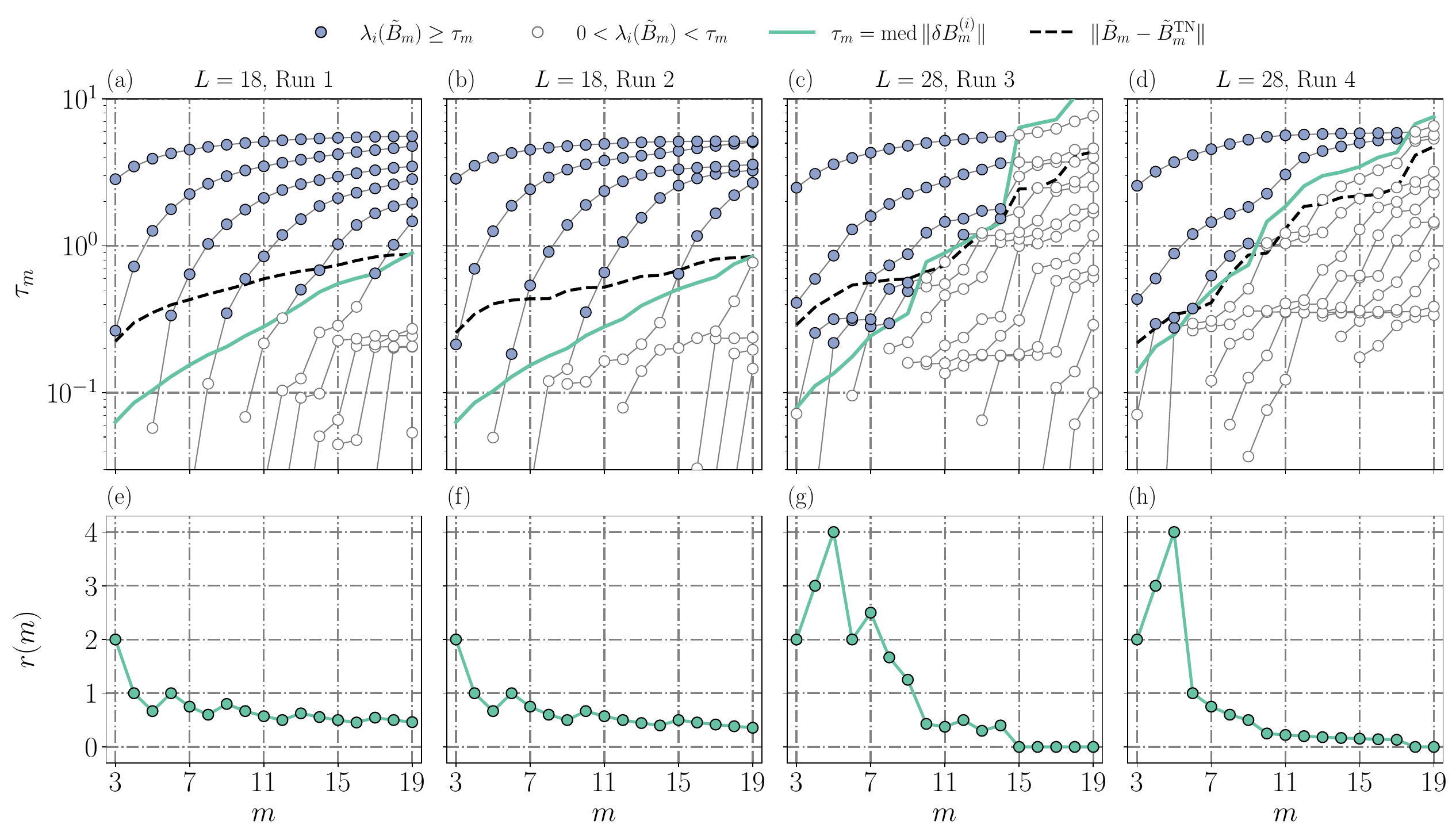}
    \caption{Evaluation of the bootstrap thresholding procedure for the individual KTR runs. In (a)-(d) we plot the positive half of the spectrum of $\widetilde{B}_m$. Dots indicate the positive eigenvalues and blue (white) colors indicate whether they are (not) kept after thresholding. Gray lines relate the eigenvalues by their ordering. Their monotonicity is a manifestation of property $\left\| \delta B_m \right\| \leq \left\| \delta B_{m+1} \right\|$. Green lines indicate the bootstrap threshold estimation $\tau_m$, to be compared with the reference $\| \widetilde{B}_m - \widetilde{B}_m^{\mathrm{TN}} \|$ indicated as the black dashed line. (e)-(f) Resolved ratio with the bootstrap threshold $\tau_m$.}
    \label{fig:threshold_figure}
\end{figure*}

KQD suffers from ill-conditioning, due to near co-linearity of the Krylov basis vectors. This obfuscates the verification of the results in a noisy setting, as the resulting ground state energy $\widetilde{\lambda}_0$ can become non-variational and take values below the true value $\lambda_0$. The thresholding procedure~\cite{epperly_2022} is conceived to remove the ill-conditioning; however, it requires an estimation of the norm of the error matrix, which is not straightforward to obtain from quantum hardware, where the dominant source of error is environmental noise, which is difficult to quantify. In this section, we develop an strategy to evaluate the threshold value using data from the quantum hardware.

We denote by $\delta B_m\coloneqq\widetilde B_m-B_m$ the total error, which contains shot noise, Trotter error, and any residual bias of the error mitigation. We omit the subindex when it is not relevant for the discussion to ease notation. Eigenvalues are ordered increasingly, $\lambda_0(\widetilde{B})\leq\lambda_1(\widetilde{B})\leq\dots \leq \lambda_{m-1}(\widetilde{B})$. $\left\| A \right\| = \max(\left| \lambda_0(A) \right|, \left| \lambda_{m-1}(A) \right|)$ denotes the spectral norm.

In thresholded KQD, the overlap matrix $\widetilde{B}$ is diagonalized before solving the GEP, and the eigenvectors with an eigenvalue $\lambda_i(\widetilde{B}) \leq \| \delta B \|$ are discarded by projecting $\widetilde{A}, \widetilde{B}$ into the subspace spanned by the remaining vectors, thus removing the eigenvectors that may appear exclusively due to noise. Ensuring the quality and consistency of Krylov methods then amounts to finding a good estimate $\tau \simeq \left\| \delta B \right\|$. 

We estimate $\tau$ from the quantum-hardware data using a Monte Carlo approach based on bootstrap \cite{Efron1993} confidence intervals. Bootstrapping is a model-agnostic statistical tool to find confidence intervals for the estimator of the moments of a certain probability distribution from a finite set of samples. We compute the confidence intervals for the expectation values obtained from the raw data and then use standard error propagation to compute the final confidence in the entries of $A, B$ after ODR post-processing (Appendix~\ref{sec:error_mitigation}). To translate these confidence intervals to a matrix norm, we assume that the errors in each of the individual entries follow a Gaussian distribution with mean $\mu = 0$ and standard deviation
\begin{subequations}
    \begin{equation}
        \sigma^2 = \frac{x_+ - x_-}{2 z_\gamma},
    \end{equation} \vspace*{-10pt}
    \begin{equation}
        z_\gamma = \Phi^{-1} \left(\frac{1 + \gamma}{2}\right),
    \end{equation}
\end{subequations}
where $x_{\pm}$ are the limits of the bootstrapping confidence intervals, $\Phi$ is the gaussian CDF and $\gamma = 0.7$ is the confidence. We sample $5000$ random matrices $\delta B^{(i)}$ from this distribution, and take $\tau := \text{med}_i \left\| \delta B^{(i)} \right\|$ as the median of the matrices.

In Fig.~\ref{fig:threshold_figure}(a)-(d) we compare the bootstrap estimation $\tau_m$ with $\| \widetilde{B}_m - \widetilde{B}_m^{\text{TN}} \|$, which we use as a reference for the true value $\left\| \delta B \right\|$; for each of the hardware runs. For low $m$, $\tau_m$ underestimates the real error. We attribute this to a multiplicative bias that remains after ODR postprocessing and is undetected by the bootstrap procedure because it does not translate to an increase in standard deviation.

The count of eigenvalues of $\tilde{B}$ provides an estimate of the information retained after thresholding. This quantity indicates which values of $m$ yield better quality results. In a noisy setting, enlarging the Krylov space has two competing effects. A new vector can add a direction that the previous vectors do not span, but its matrix elements $\widetilde{B}_{0, m}$ and $\widetilde{A}_{0, m}$ are estimated from the deepest circuits, and this error propagates to all principal submatrices of the pencil $(\widetilde{A}, \widetilde{B})$. We regard a direction of the Krylov space as carrying usable information when its weight exceeds the noise and define the \textit{resolved rank} for a certain threshold $\tau$ as
\begin{equation}
    R(m, \tau) = \left| \left\{ \lambda_i(\widetilde{B}_m) : \lambda_i(\widetilde{B}_m) \geq \tau \right\} \right|.
\end{equation}
Where $|.|$ denotes the size of a set. The Cauchy interlacing theorem \cite{johnson1985matrix} ensures
\begin{equation}
    \lambda_{i}(\widetilde{B}_{m+1}) \leq \lambda_{i}(\widetilde{B}_{m}) \leq \lambda_{i+1}(\widetilde{B}_{m+1}),
\end{equation}
thus $R(m, \tau) \leq R(m+1, \tau) \leq R(m, \tau) + 1$ at fixed $\tau$. Now let us introduce a dependence of the threshold on the Krylov dimension $\tau_m$. This is reasonable, since $\left\| \delta B_m \right\| \leq \left\| \delta B_{m+1} \right\|$, as the first is a principal submatrix of the second. The growth of $R(m, \tau_m)$ from $m$ to $m+1$ is also bounded by 1. Note that
\begin{subequations}
    \begin{equation}
        R(m+1, \tau_{m+1}) - R(m, \tau_{m}) = g_m - \ell_m
        \label{eq:range_difference}
    \end{equation}
    with
    \begin{align}
        g_m &= R(m+1, \tau_m) - R(m, \tau_m) \in \left\{0, 1\right\}, \\
        \ell_m &= R(m+1, \tau_{m}) - R(m+1, \tau_{m+1}) \geq 0,
    \end{align}
\end{subequations}
The directions gained after increasing the Krylov dimension and lost after increasing the threshold, respectively. If $\eqref{eq:range_difference}$ is positive, increasing $m$ yields more information than noise. If it vanishes, a new vector adds as much new information as noise. If it is negative, the addition of a new vector is detrimental. Define
\begin{equation}
    r(m) = \frac{R(m, \tau_m)}{m-R(m, \tau_m)}
\end{equation}
the \textit{resolved ratio}. We empirically check that this value estimates the Krylov dimensions at which the energy takes a local minimum, as shown in  Fig.~\ref{fig:results_main}(a--b). Fig.~\ref{fig:threshold_figure}(e--h) shows $r(m)$ for each KTR run.

\begin{figure}
    \centering
    \includegraphics[width=\linewidth]{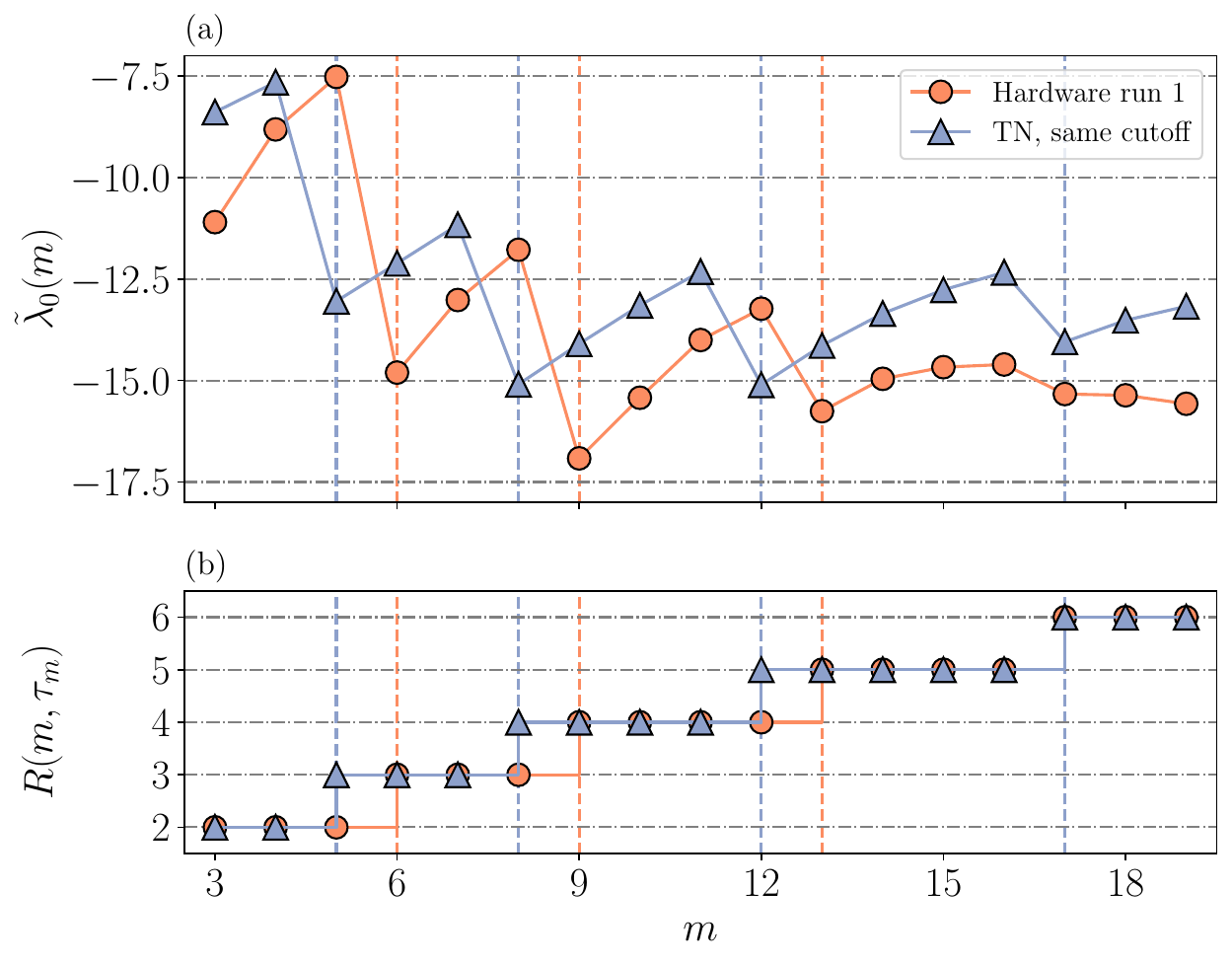}
    \caption{Minimum Ritz value $\lambda_m$ of the order-$m$ thresholded matrix pencil (upper plot) and resolved rank $R(m,\tau_m)$ (lower plot) for the configuration $N=35$. Solid vertical lines indicate increases in resolved rank.}
    \label{fig:eig-vs-rank}
\end{figure}

The oscillatory behaviour of the thresholded Ritz value in Fig.~\ref{fig:results_main} is largely associated with changes in the resolved rank. For fixed $m$, denote by $\mathcal U_m^{(R)}$ the eigenspace corresponding to the $R$ largest positive eigenvalues of $\widetilde B_m$. The thresholded estimate is
\begin{equation}
\label{eq:lambda-rank}
\widetilde \lambda_m^{(R)}
=\min_{\substack{x\in\mathcal U_m^{(R)}\\x\ne0}}
\frac{x^\dagger\widetilde A_m x}{x^\dagger\widetilde B_m x}.
\end{equation}
Since $\mathcal U_m^{(R)}\subseteq\mathcal U_m^{(R+1)}$, minimization over the larger space gives
$\widetilde \lambda_m^{(R+1)}\leq\widetilde \lambda_m^{(R)}$. This indicates why an increase in rank can contribute to downward steps in the eigenvalue estimate, as illustrated by Fig.~\ref{fig:eig-vs-rank}. We note that \eqref{eq:lambda-rank} compares energies for fixed $m$, and so the retained subspaces at successive $m$ values need not be nested, hence the non-monotonic behavior in the plot.

We note that the bootstrap thresholding procedure cannot detect biases in the pencil entries when they manifest without an increase in standard deviation. We empirically observe that a large number of Pauli Twirling (PT) randomizations (Appendix~\ref{sec:error_mitigation}) reduces the deviation between the bootstrap threshold estimation and the true error norm. The quantum state that maximizes uncertainty on every observable is the maximally mixed state, which is the fixed point of the depolarizing noise channel. This channel belongs to the family of Pauli channels onto which PT effectively projects the noise. We attribute this desirable increase in the standard deviation to this channel contributing more to the total noise.

\subsection{Pencil denoise} \label{subsec:denoising}

The stochastic nature of environmental noise in quantum hardware enables the development of efficient, model-agnostic signal denoising techniques to improve the quality of matrix pencil entries. In this section, we introduce a Bayesian signal denoising procedure tailored to any flavor of KQD algorithm. This method combines $N_r > 1$ hardware runs and introduces them as parameters of a convex optimization problem.

In Bayesian denoising, we consider the entries of the noiseless $M$ and noisy $\widetilde{M}$ pencils as random variables. Bayes theorem
\begin{equation}
    P(M | \widetilde{M}) = \frac{P(\widetilde{M}|M)\,P(M)}{P(\widetilde{M})}
\end{equation}
relates the probabilities of occurrence of the noisy $P(\widetilde{M})$ and noiseless $P(M)$ pencils in the space of all possible pencils, given their likelihoods $P(M|\widetilde{M})$ and $P(\widetilde{M} | M)$. In this setting, the results from each of the hardware runs are samples from the probability distribution $P(\widetilde{M})$. This statistical reasoning opens a path to an estimate of a noiseless pencil from a noisy one with minimal statistical assumptions on the noise. This is done by maximizing the likelihood $P(M|\widetilde{M})$ given $P(\widetilde{M} | M)$, which encodes the assumptions on the noise, and $P(M)$ (\textit{prior distribution}), encoding the known properties of the noiseless pencil. $P(\widetilde{M})$ is ignored as it is not relevant for likelihood maximization. For the present use case, the resulting optimization program is convex and can be solved efficiently.

To formulate such optimization program, let us first define $P(M)$. The matrices in the noiseless pencil $M$ fulfill the following algebraic properties.

(\textit{i}) $\left\| A \right\| \leq mL + (g+1)(L-1)$.

\textit{Proof.} First note that $\| A \| \leq \| T \| \|H \|  = \|H \|$ and apply the triangle inequality with $\left\| Z_k \right\| = \left\| X_k \right\| = 1$ \hfill $\square$

(\textit{ii}) $B \succeq 0$ is semi-positive definite. 

\textit{Proof.} Expand the initial state in the basis of eigen-energies $\ket{\psi_0} = \sum_{n} c_n \ket{E_n}$ and substitute into \eqref{eq:kqd-mat-entries_B}
\begin{subequations}
    \begin{equation}
        B_{k, l} = \sum_n \left| c_n \right|^2 e^{-\imath E_n\Delta t(l-k)}.
        \label{eq:B_entries_explicit}
    \end{equation}
    Then, for any vector $\vb{u} = \sum_k u_k \ket{v(t_k)}$ in Krylov space
    \begin{equation}
        \begin{aligned}
            \vb{u}^\dagger B \vb{u} &= \sum_{n} \left| c_n \right|^2 \left( \sum_{k} u_k e^{-\imath k E_n \Delta t} \right)^* \left( \sum_{l} u_l e^{-\imath l E_n \Delta t} \right) \\
            & = \sum_n \left| c_n \right|^2 \left| \sum_{k} u_k e^{-\imath E_n k \Delta t} \right|^2 \\
            & \geq 0. 
        \end{aligned}
    \end{equation}
\end{subequations}

\hfill $\square$ 

(\textit{iii}) The centered column-difference matrix $D_{k, l} = (A_{kl-1} - A_{kl+1}) \succeq 0$ is positive semi-definite.

\textit{Proof.} First note the identity \cite{mariella2025quantumkrylovsubspacediagonalization}
\begin{equation}
    \langle v(h) | \, T \, | v(h) \rangle = 2 \int_0^h \langle v(\tau) | \, (\imath \mathcal{H} T) \, | v(\tau) \rangle \, \mathrm{d}\tau + c.
\end{equation}
We take inspiration from it to define $D$ and, following the same steps as before
\begin{subequations}
    \begin{equation}
        A_{k, l} = -\imath \sum_n \left| c_n \right|^2 E_n e^{-\imath E_n \Delta t (l-k)},
    \end{equation}
    \begin{equation}
    \begin{aligned}
        \vb{u}^\dagger D \vb{u} &= 2\sum_n \left| c_n \right|^2 E_n \sin(E_n\Delta t) \left|  \sum_k u_k e^{\imath E_n k \Delta t}  \right|^2 \\
        & \geq 0
    \end{aligned}
    \end{equation}
\end{subequations}
\hfill $\square$

We then define the prior distribution
$P(M) \propto \boldsymbol{1}_{\mathcal{C}}$ as the uniform distribution over the convex set $\mathcal{C}$ of matrices satisfying properties
(\textit{i})--(\textit{iii}). Normalization is irrelevant for the optimization program. This choice corresponds to an uninformative prior: no information about the denoised pencil
is assumed beyond its algebraic structure.

To define the likelihood $P(\widetilde{M} | M)$, we must make some assumptions on the noise. In the same spirit as for the bootstrap threshold estimation (Sec.~\ref{subsec:threshold}), we introduce the Gaussian likelihood
\begin{equation}
    P(\widetilde{M} | M) \propto \prod_{k,r} \exp\left[ -\frac{(A_{0k} - \widetilde{A}_{0k}^{(r)})^2}{2(\sigma_{A, 0 k}^{(r)})^2} -\frac{(B_{0k} - \widetilde{B}_{0k}^{(r)})^2}{2(\sigma_{B, 0 k}^{(r)})^2} \right],
\end{equation}
where the index $r$ runs over the KTR executions and $\sigma_{r, 0k}^A$, $\sigma_{r, 0k}^B$ denote the empirical bootstrap standard deviations for the individual matrix entries in each of the executions. We use the Hermitian-Toeplitz structure of the matrices and restrict to the first row.

\begin{figure}
    \centering
    \includegraphics[width=0.99\linewidth]{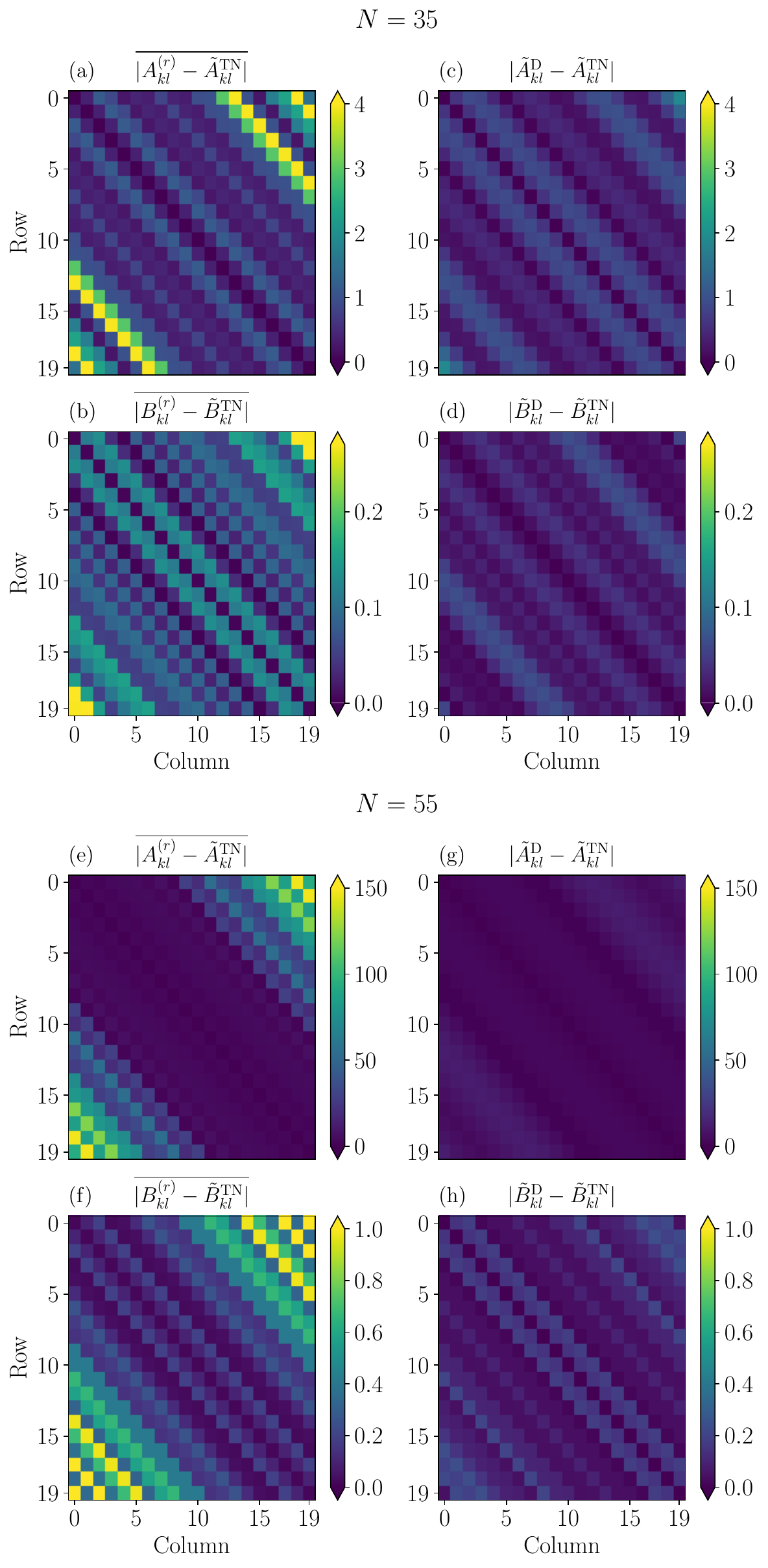}
    \caption{Evaluation of the pencil denoising procedure. Mean error per entry among the two KTR runs for (a--b) $N=35$ and (e--f) $N=55$. Error of the denoised pencil entries for (c--d) $N=35$ and (g--h) $N=55$.}
    \label{fig:denoising_figure}
\end{figure}

The denoising optimization program is thus
\begin{equation}
    \begin{aligned}
        \max_{M} \quad & -\log P(M | \widetilde{M}) \\
        \mathrm{s.t.} \quad & \left\| A \right\| \leq mL + (g+1)(L-1), \\
        & B \succeq 0, \\
        & D \succeq 0.
    \end{aligned}
    \label{eq:denoising_program}
\end{equation}
We take the standard practice of using the log-likelihood as the cost function. We solve \eqref{eq:denoising_program} using the \texttt{SCS} solver \cite{odonoghue:21} through the \texttt{cvxpy} interface \cite{diamond2016cvxpy}. In Fig.~\ref{fig:denoising_figure} we compare the absolute error in the entries of the denoised matrices $| \widetilde{A}_{k, l}^{\mathrm{D}} - \widetilde{A}_{k, l}^{\mathrm{TN}} |$ against the mean errors among the different runs $\overline{| \widetilde{A}_{k, l}^{(r)} - \widetilde{A}_{k, l}^{\mathrm{TN}} |}$. In Table~\ref{tab:denoising_error_norms} we quantify the improvement in the error norms of the different matrices. 

\begin{table}
  \centering
  \caption{Operator norm error of the KTR pencil against the MPS pencil at $m = 15$.}
  \label{tab:denoising_error_norms}
  \begin{tabular*}{\columnwidth}{@{\extracolsep{\fill}} cc ccc @{}}
    \toprule
    & & $\overline{\Vert X^{(r)} - \widetilde{X}^{\mathrm{TN}} \Vert}$ & $\Vert \widetilde{X}^{\mathrm{D}} - \widetilde{X}^{\mathrm{TN}} \Vert$ & Improvement ($\%$) \\
    \midrule
    \multirow{2}{*}{$N = 35$} & $A$ & 8.532 & 6.059 & 29.0 \\
                              & $B$ & 0.710  & 0.255 & 64.1 \\
    \midrule
    \multirow{2}{*}{$N = 55$} & $A$ & 151.421 & 44.009 & 70.9 \\
                              & $B$ & 2.316 & 0.889 & 61.6 \\
    \bottomrule
  \end{tabular*}
\end{table}

We observe a significant reduction in the error, yet some remains. This implies that we must apply thresholding to ensure consistency. To estimate this threshold, we generate $N_b = 50$ batches of $N_r$ synthetic noisy pencils by applying Gaussian noise to $\widetilde{M}^{\mathrm{D}}$, with the empirical standard deviation of each run, and solve \eqref{eq:denoising_program} for each batch. Let $\widetilde{B}_m^{\mathrm{d_i}}$ be the result of each of the $N_b$ synthetic denoising instances. We take $\tau_m = \mathrm{med}_i \, \| \widetilde{B}_m^{\mathrm{d}_i} - \widetilde{B}_m^{\mathrm{D}} \|$. In Fig.~\ref{fig:results_main}(c) we plot $\tau_m$ as a function of $m$.

\section{Conclusion and Outlook}
We have successfully implemented Krylov Time Reversal (KTR) on \texttt{ibm\_basquecountry}. Notably, KTR does not rely on ground-state sparsity (w.r.t. the computational basis states); therefore, when applicable, it is a viable alternative to well-established sample-based diagonalization methods \cite{Robledo_Moreno_2025}. In this regard, we have developed novel, data-driven thresholding and denoising techniques that extend the applicability and stability of standard KQD methods in realistic settings. These additions to KQD solidify the utility of these methods and extend to the early-fault-tolerant regime, when some small logical error rate is tolerated. Moreover, KTR offers the additional benefit of halving the total evolution time, thereby enhancing efficiency across both near-term and fault-tolerant architectures. 

Future work could integrate more efficient approaches to reduce the overhead of global observable measurements, such as classical shadows \cite{huang2020predicting}, and identify other physical models for which KTR is applicable. Additionally, a complete assessment of the algorithmic complexity of KQD methods in a fault-tolerant setting would enable fair comparisons between different approaches within this family. In turn, developing quantum algorithms that do not rely on heavy classical computation is relevant to assessing and improving the capabilities of quantum processors.

\section*{Code and Data availability}

The data generation code and the data generated and analyzed during this study can be obtained from the corresponding author upon reasonable request. \\

\section*{Acknowledgments}
Generative AI tools were used for language editing, coding, and suggesting candidate
references, which the authors independently verified.
The authors assume responsibility for all content.

We acknowledge BasQ-Ikerbasque for access to the IBM machines that allowed us to complete this project.

We acknowledge the Quantum Algorithm Engineering team at IBM for their continuous support during the development of this project.

J.C. acknowledges the financial support from the PIF 2022 grant funded by UPV/EHU.

E.R. acknowledges the financial support received from the IKUR Strategy under the collaboration agreement between the Ikerbasque Foundation and UPV/EHU on behalf of the Department of Education of the Basque Government. E.R. acknowledges support from the BasQ strategy of the Department of Science, Universities, and Innovation of the Basque Government.

This work has been partially funded by the Eric \& Wendy Schmidt Fund for Strategic Innovation through the CERN Next Generation Triggers project under grant agreement number SIF-2023-004.

\bibliography{refs}

\appendix

\section{Non-orthogonality of the quantum Krylov basis} \label{app:speed-limit-non-orthogonality}

Quantum speed limits constrain the overlap between successive Krylov basis vectors and preclude their orthogonality. In particular, the Mandelstam--Tamm bound~\cite{mandelstam1991uncertainty} sets a lower limit on the time $\tau_\perp$ that a state undergoing unitary evolution needs to evolve into an orthogonal state,
\begin{equation}
    \tau_{\perp} \geq \frac{\pi}{2 \Delta E} \geq \frac{\pi}{\lambda_{\max} - \lambda_{\min}},
    \label{eq:speed_limit}
\end{equation}
where the second inequality follows from Popoviciu's inequality on variances, $\Delta E \leq (\lambda_{\max} - \lambda_{\min})/2$. Both inequalities are saturated only by the initial state $\ket{\psi} = (\ket{\lambda_{\min}} + \ket{\lambda_{\max}})/\sqrt{2}$, up to relative phases. Preparing this state requires prior knowledge of the extremal eigenstates, which is unavailable except in trivial cases. Since the right-hand side of Eq.~\eqref{eq:speed_limit} coincides with the maximum time step prescribed by KQD theory, $\Delta t \leq \pi/(\lambda_{\max} - \lambda_{\min})$~\cite{epperly_2022}, successive Krylov vectors are non-orthogonal for every other initial state. Consequently, standard KQD cannot obtain a fully orthogonal Krylov basis unless additional algorithmic ingredients are introduced~\cite{rammal2026orthogonalquantumkrylovdiagonalisation}.

\begin{figure*}[!ht]
    \centering
    \begin{subfloat}[Initial state preparation.]{
        \centering 
        \includegraphics[height=0.26\paperheight]{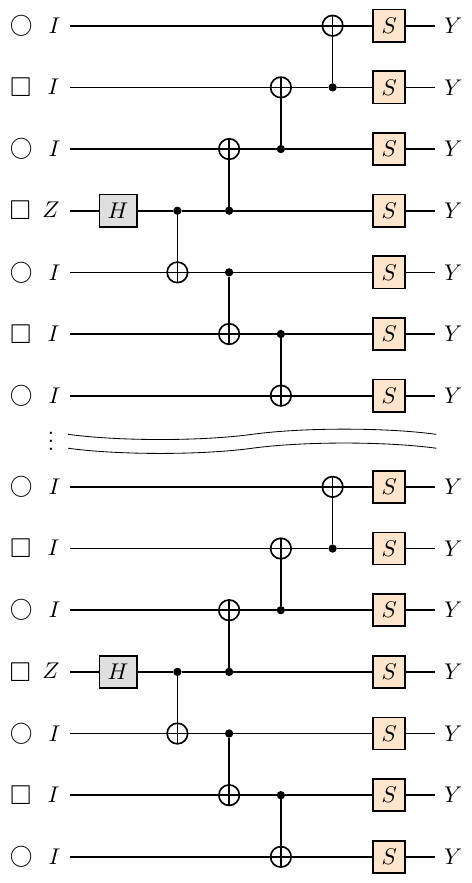}
    } \end{subfloat}
    \begin{subfloat}[$2^{\mathrm{nd}}$ order Trotter layer.]{
        \centering 
        \includegraphics[height=0.26\paperheight]{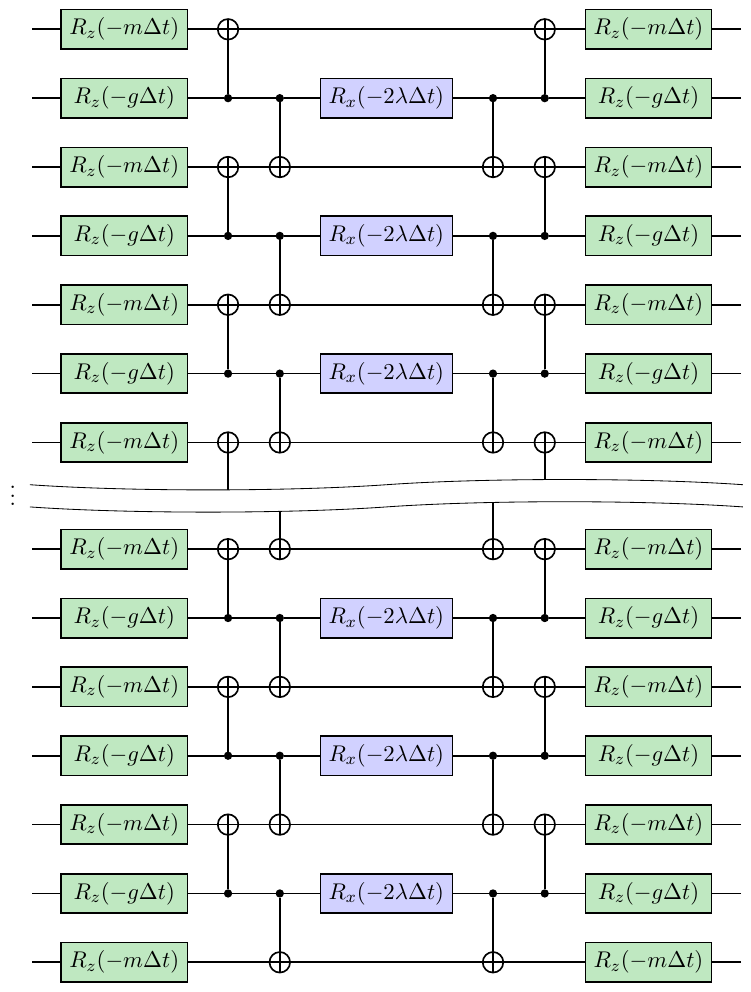}
    } \end{subfloat}
    \begin{subfloat}[$\mathcal{S}_1$ diagonalization.]{
        \centering 
        \includegraphics[height=0.26\paperheight]{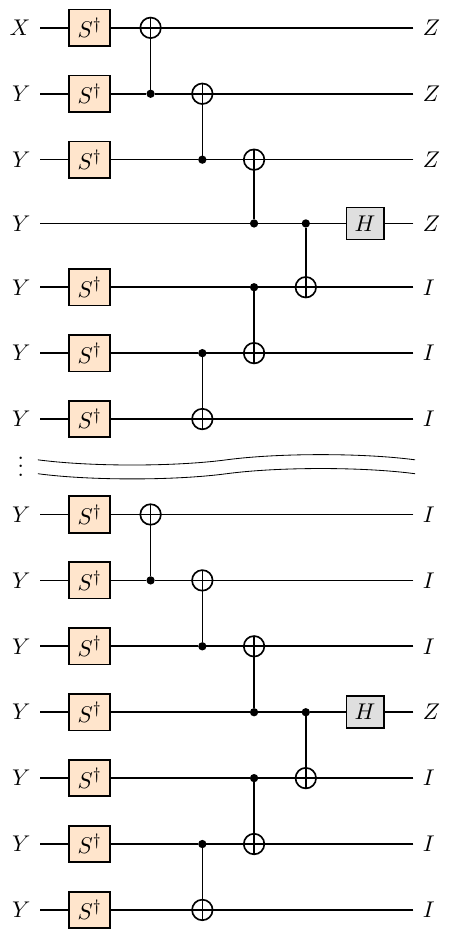}
    } \end{subfloat}
    \begin{subfloat}[$\mathcal{S}_3$ diagonalization.]{
        \centering 
        \includegraphics[height=0.26\paperheight]{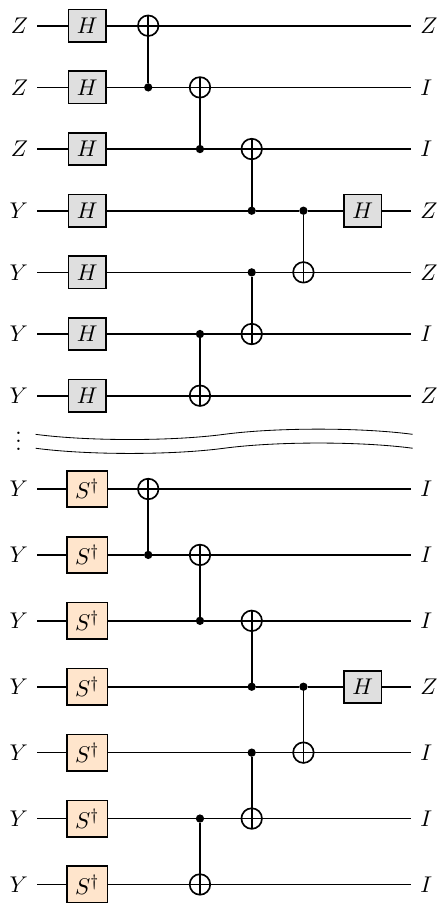}
    } \end{subfloat}
    \caption{Circuit primitives of KTR for the $\mathbb{Z}_2$-Higgs model. The block size in initialization and diagonalization circuits is $d = 7$. We show their first and last blocks. The diagonalization circuit for $T$ is the inverse of (a). In (a), (c) and (d), we display the mapping realized by the Clifford circuit among relevant Pauli observables on the sides of the circuits.}
    \label{fig:circuits}
\end{figure*}

\section{Block-GHZ diagonalization circuits} \label{app:block_ghz}

Any set of commuting observables can be measured simultaneously from a single circuit execution. However, quantum devices can often measure only individual qubits in the computational basis. This implies that measuring the expectation value of non-diagonal commuting operators $\mathcal{S}_C$ requires a basis change. The \textit{stabilizer formalism} \cite{Dehaene_2003} determines this basis change. It is the inverse of the unitary $C$ that maps the state $\ket{\bar{0}} \equiv \bigotimes_{k=1}^N \ket{0}_k$ into the \textit{stabilizer state} $\ket{C}$ of all the operators in $\mathcal{S}_C$.
\begin{subequations}
    \begin{equation}
        \ket{C} = C\ket{\bar{0}},
    \end{equation}
    \begin{equation}
        P\ket{C} = \ket{C} \hspace{8pt} \forall P\in \mathcal{S}_C.
    \end{equation}
\end{subequations}
When $\mathcal{S}_C$ is a closed group, $\ket{C}$ is unique. When this is not the case, different extensions of the given set to \textit{stabilizer groups} lead to distinct diagonalization circuits. The stabilizer group of $\ket{\bar{0}}$ is generated by $\left\{ Z_k \right\}_{k=1}^N$. Several general strategies exist for finding observable groupings and their corresponding diagonalization circuits \cite{PhysRevA.69.022316, markov2008optimal, Crawford_2021}. In our case, the observables retain enough structure that we can manually design the diagonalization circuits, but we must respect the hardware connectivity constraints \cite{Miller_2024} to minimize depth. 

Consider a block of the chain with $d$ qubits and let $d=7$ for visualization purposes. In this section, Pauli subindices refer to the qubits within the block. The following circuit 
\begin{equation*}
    \scalebox{0.7}{
    \begin{quantikz}
        \qw & \qw & \qw & \qw & \targ{} & \qw & \qw \\
        \qw & \qw & \qw & \targ{} & \ctrl{-1}  & \qw & \qw \\
        \qw & \qw & \targ{} & \ctrl{-1} & \qw & \qw & \qw  \\
        \qw & \gate[style=hgate]{H} & \ctrl{-1} & \ctrl{1} & \qw  & \qw & \qw \\
        \qw & \qw & \qw & \targ{} & \ctrl{1} & \qw & \qw  \\
        \qw & \qw & \qw & \qw & \targ{} & \ctrl{1} & \qw  \\
        \qw & \qw & \qw & \qw & \qw & \targ{} & \qw 
    \end{quantikz}}
\end{equation*}
implements the GHZ state preparation $\ket{\bar{0}} \mapsto \frac{1}{\sqrt{2}}\left[ \ket{\bar{0}} + \ket{\bar{1}} \right]$, and is optimal in terms of depth under the constraint of nearest-neighbor connectivity. The stabilizer group of the GHZ state is generated by
\begin{equation}
     \mathcal{S}_{\mathrm{GHZ}} = \left\{ Z_1 Z_2,  Z_2 Z_3, \dots Z_{d-1} Z_d, \bigotimes_{k=1}^d X_k  \right\}.
\end{equation}
Single-qubit rotations map these operators into generators of stabilizer groups containing $T$, $\mathcal{S}_1$, and $\mathcal{S}_3$. Note the following identities $H^\dagger ZH =X$, $S^\dagger ZS=Z$ and $S^\dagger X S = -Y$. We omit phases, as they are not relevant to the discussion. However, they must be taken into account in the measurement process. It follows that $\bigotimes_{k=1}^d X_k \mapsto T$ after applying $S$ to all qubits, as in Fig. \ref{fig:circuits}(a). A stabilizer state of $\mathcal{S}_1$ is found by applying $S$ to all qubits except the center-most one, as in the first block of Fig.~\ref{fig:circuits}(c). In this case, the generators become
\begin{equation}
    \mathcal{S}'_{1} = \left\{ Z_1 Z_2, Z_2Z_3, \dots Z_{d-1} Z_d, Q_{\lceil d/2 \rceil}  \right\},
    \label{eq:s1_prime}
\end{equation}
which already contains $Q_{\lceil d/2 \rceil} \in \mathcal{S}_1$ \eqref{eq:S_1}. The rest of operators in $\mathcal{S}_1$ are generated from the products
\begin{equation}
    Q_k = Q_{\lceil d / 2 \rceil} \prod_{l = k}^{\lceil d/2\rceil} Z_l Z_{l+1},
\end{equation}
where the product may run increasingly or decreasingly. This implies that the circuit in Fig.~\ref{fig:circuits}(c) diagonalizes $\mathcal{S}_1$. A stabilizer state of $\mathcal{S}_3$ is found after the application of $H$ over all the qubits
\begin{equation}
     \mathcal{S}'_{3} = \left\{ X_1 X_2,  X_2 X_3, \dots X_{d-1} X_d, \bigotimes_{k=1}^d Z_k  \right\},
\end{equation}
which generates $\mathcal{S}_3$ \eqref{eq:S_3} with the following products
\begin{equation}
    R_{(\boldsymbol{n}, \boldsymbol{n}+1)} = \left( \bigotimes_{\boldsymbol{m} \notin \left\{ \boldsymbol{n}, \boldsymbol{n+1} \right\}} X_{\boldsymbol{m}} X_{(\boldsymbol{m}-1, \boldsymbol{m})} \right) \left( \bigotimes_{k = 1}^d Z_k \right).
\end{equation}
Fig.~\ref{fig:circuits}(d) shows the corresponding diagonalization circuits. The circuits for the complete chain are built from the tensor product of the stabilizers/diagonalizers of each block.

\begin{figure*}
    \centering
    \includegraphics[width=0.95\linewidth]{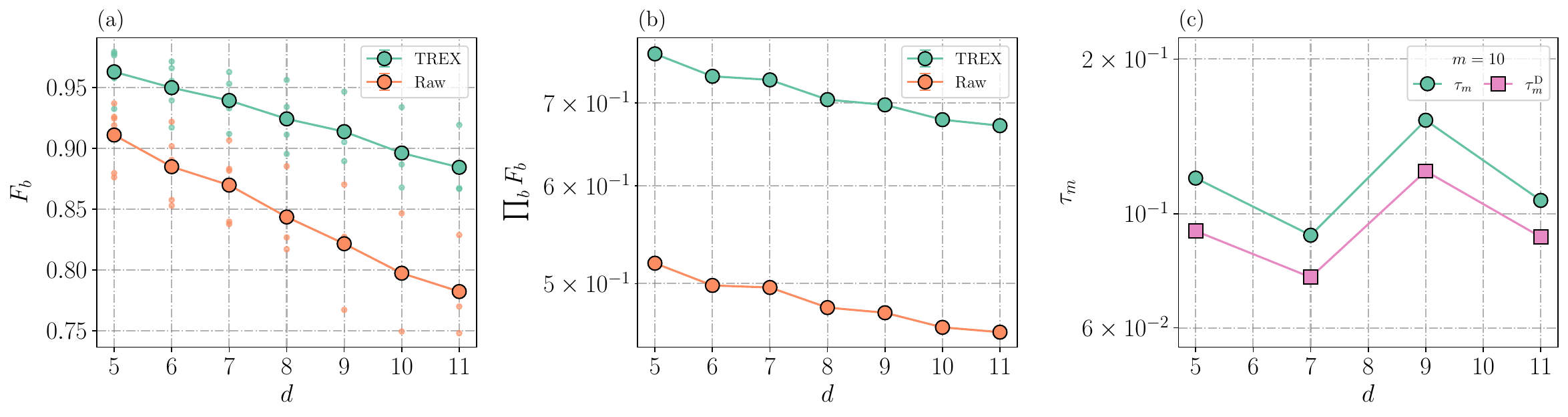}
    \caption{Performance of the block-GHZ diagonalization circuits for the $T$ operator, as a function of the block size $b$, on a $L=18$ chain with 35 qubits. (a) Mean fidelity per block $F_b$; faint dots represent the fidelity of each block. (b) Fidelity of the stabilizer state $\ket{v_0}$. Both quantities decrease monotonically with increasing block size. (c) Bootstrap threshold as a function of the block size, for $\tilde{M}^{(1)}$ (green curve) and $\tilde{M}^{(\mathrm{D})}$ (pink curve). The diagonalization circuits tend to accumulate errors from the last Trotter layer into the measured qubits, resulting in error cancellation that makes the threshold value nonmonotonic with block size. This data leads us to choose $d=7$ in our simulations.}
    \label{fig:ghz_fidelity}
\end{figure*}

Larger blocks yield lower-weight diagonal operators and fewer circuit repetitions at the expense of larger circuit depth. In a noisy setting, an optimal block size $d$ minimizes measurement error. Under Pauli noise, the entangling structure of GHZ circuits concentrates errors in the qubits measured after diagonalization. We thus expect some error cancellation for larger $d$. To find the optimal block size for the GHZ diagonalization circuits in our noisy setting, we estimate the fidelity of the block-GHZ states and the noise threshold as a function of $d$ in Fig.~\ref{fig:ghz_fidelity}. We use the \textit{parity oscillation fidelity estimation} method \cite{javadiabhari2025bigcatsentanglement120} to measure the fidelity efficiently. We observe a monotonic decrease in both the per-block fidelity $F_b$ and the total fidelity with $d$ (Fig.~\ref{fig:ghz_fidelity}(a-b)). As expected, we observe an error-cancellation effect reflected in the non-monotonic threshold value. This is compatible with the decrease in fidelity because diagonal observables are altered only by $X$-errors that reach the physical measurement stage. Following the data, we set $d = 7$ for the hardware experiments of Sec.~\ref{subsec:result-q-hardware}.

\section{Error suppression and mitigation} \label{sec:error_mitigation}

To reduce the impact of hardware-level noise when evaluating the pencil entries, we use standard error suppression and mitigation techniques. We distinguish between circuit-level (error suppression) and classical postprocessing (error mitigation) techniques.

For error suppression, we introduce Dynamical Decoupling (DD) with the XY4 sequence \cite{maudsley1986modified} to reduce the crosstalk error. Crosstalk refers to undesired interactions between idling and active qubits, mediated by pulses that implement operations on active qubits, from which idling ones are not completely isolated. DD introduces additional pulses that leave the circuit output invariant during qubit idling times. These pulses reduce the interaction of the idling qubits with their environment. Our circuits are dense during time evolution; thus, DD has a greater effect during state preparation and diagonalization. 

To mitigate the accumulation of coherent errors arising from entangling gates, we introduce Pauli-Twirling \cite{PhysRevA.94.052325}. This technique consists on the introduction of random Pauli gates around Clifford entangling gates, such that the latter are left invariant under such conjugation. Given a shot budget $N_s$ for each circuit, the Pauli Twirling randomizations are introduced at the shot level. Thus, $N_r$ randomizations contribute to the same expectation-value estimate, and $N_s = N_r N_{rs}$, with $N_{rs}$ the number of shots per randomization. In our experiments set $N_s = 2^{16}$ and $N_{r} = 2^{10}$. This procedure effectively projects the noise quantum channel of entangling gates to a Pauli channel. Pauli errors do not remain Pauli after propagation through rotations; however, PT prevents the accumulation of coherent errors.

To mitigate the remaining noise after error-suppression techniques, we apply Operator Dephasing Renormalization (ODR) \cite{PRXQuantum.5.020315}. This post-processing technique assumes Pauli noise at the measurement stage, leading to the following relation between the noisy $\langle P \rangle_\mathrm{n}$ and noiseless $\langle P \rangle_0$ Pauli expectation values.
\begin{equation}
    \left\langle P \right\rangle_{0} = (1-\alpha_P)\left\langle P\right\rangle_{\mathrm{n}},
\end{equation}
with $\alpha_P = 1 - 2 \sum_{k \in \mathcal{A}_P} w_k$, and $w_k$ the weights of the Pauli Krauss operators that anticommute with $P$. We estimate this quantity after executing a calibration circuit with a classically efficient, computable noiseless output. For ODR to be effective, the calibration circuit must generate a noise channel similar to the simulation one. The empirical value of $\alpha_{\mathrm{P}}$ depends both on the circuit and the observable. Accordingly, we run one calibration circuit per observable grouping and compute $\alpha_P$ individually for each observable in the group. We choose mirror circuits for calibration. That is, Trotter circuits with half of their layers inverted, which yields the identity. For circuits with an odd number of layers, we set the couplings in the last layer to zero. We include the state preparation and measurement stages in the calibration circuit. In calibration, we always use the inverse of the diagonalization circuit for state preparation so that all calibration observables yield an expectation value of $+1$. The resulting calibration circuit maintains the same entangling structure and only single-qubit gates vary between calibration and simulation circuits.

\section{Additional Hardware run data}

\begin{figure*}
    \centering
    \includegraphics[width=0.8\linewidth]{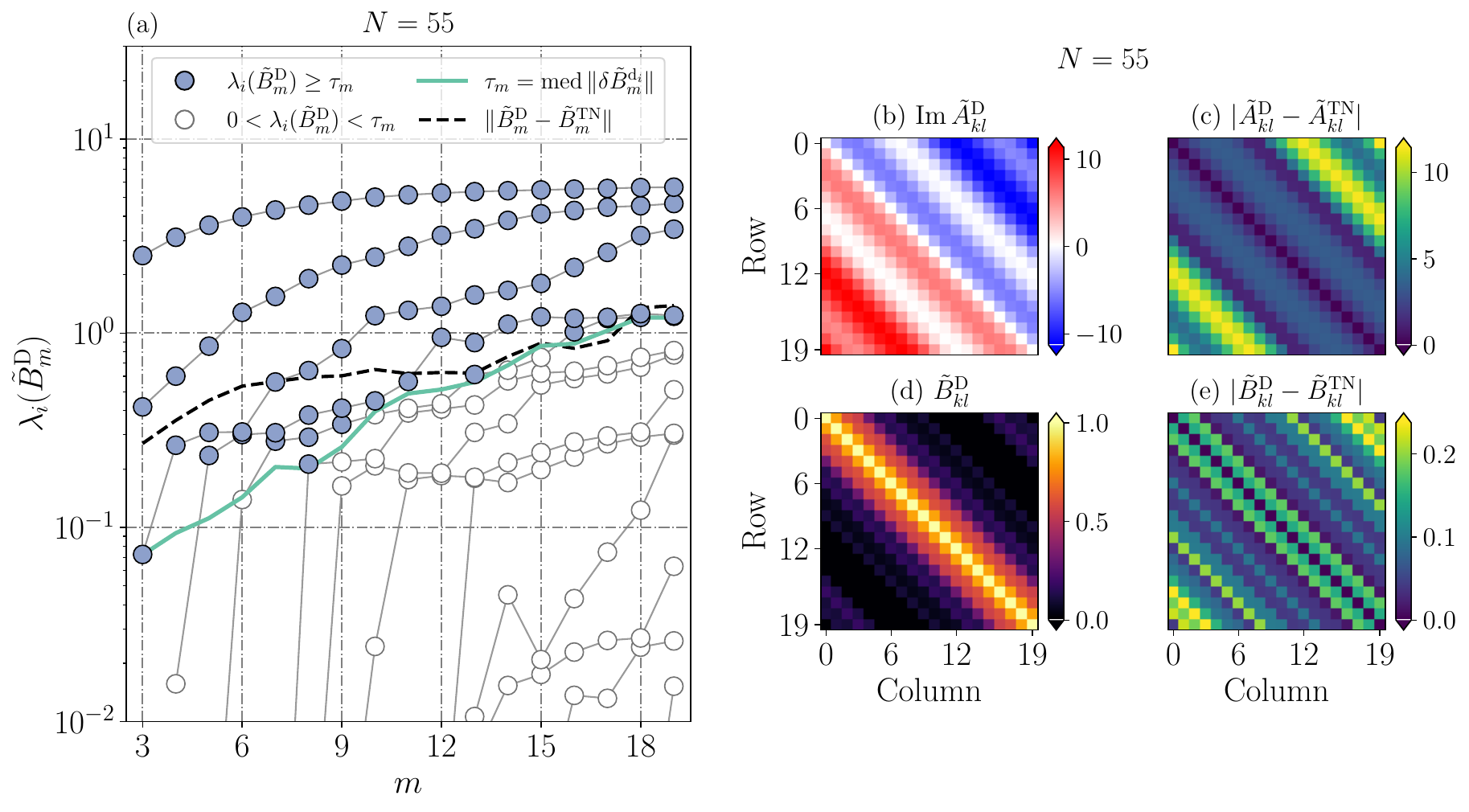}
    \caption{Additional data of the $N=55$ KTR execution. (a) Spectrum of the denoised $\widetilde{B}^{\mathrm{D}}$. (b--e) Matrix entries of the denoised pencil $\tilde{M}^{\mathbb{D}}$}
    \label{fig:additional_data_large}
\end{figure*}

In Fig.~\ref{fig:additional_data_large}, we show the denoised spectrum and pencil entries for the $N=55$ run.

\section{Hardware details}
\label{app:hardware}

\begin{figure*}
    \centering
    \includegraphics[width=0.8\textwidth]{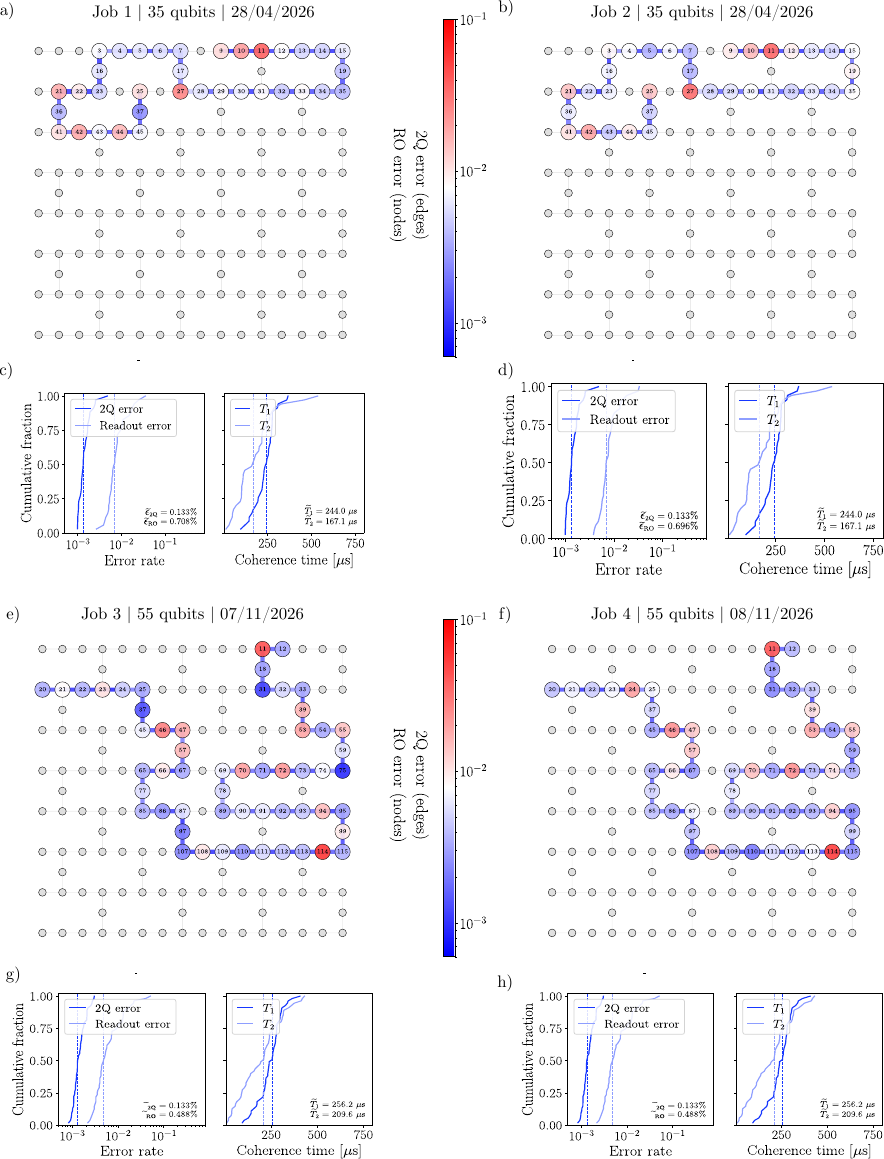}
    \caption{Calibration data collected at the time of execution of the jobs that provide the main results. (a), (b), (e), (f) Jobs' layout. Colors indicate the readout (RQ) and entangling (2Q) error in the qubits and couplers involved in the execution. (c), (d), (g), (h) Cumulative fraction of 2Q and RQ errors across all qubits on the chip.}
    \label{fig:calibration}
\end{figure*}

We ran the hardware experiments on \texttt{ibm\_basquecountry}, an IBM Heron r2 processor with 156 fixed-frequency, programmable transmon qubits and a heavy-hex coupling map. This device operates at 3.8k circuits per second. Before execution, the circuits (Fig.~\ref{fig:circuits}) are transpiled to the native gate set $\{ \sqrt{X}, R_z(\theta), X, CZ \}$. $R_z(\theta)$ gates are virtually implemented via phase shifts on the pulses implementing the next gate \cite{McKay_2017}. We set \texttt{optimization\_level = 3} to optimize the circuit after transpilation. We run randomized benchmarking \cite{PhysRevA.85.042311} experiments before measuring each observable batch \eqref{eq:pencil_observables} to detect large oscillations in the calibration and change the layout accordingly. However, we do not observe this phenomenon in any execution. We use Qiskit's transpiler to find the best layout given the calibration data. In Fig.~\ref{fig:calibration}, we provide calibration data at the time of execution for the different runs. Each job, including calibration and simulation, runs for $135$ min.

\vfill

\end{document}